\documentclass[a4paper,11pt]{article}
\usepackage{jheppub_mod}
\usepackage[T1]{fontenc}

\usepackage{hyperref}
\usepackage{graphicx}
\usepackage{amsmath,amssymb,mathtools,slashed}
\usepackage{booktabs,tabulary}
\usepackage{dsfont}
\usepackage{color}
\usepackage{multirow}
\usepackage{subcaption}
\usepackage{braket}
\usepackage{adjustbox}
\usepackage{footmisc}

\newcommand{\be}{\begin{equation}}
\newcommand{\ee}{\end{equation}}

\newcommand{\eps}{\epsilon}

\newcommand{\cO}{\mathcal{O}}

\newcommand{\GeV}{\,\text{GeV}}

\renewcommand{\Im}{\text{Im}\,}
\renewcommand{\Re}{\text{Re}\,}

\allowdisplaybreaks[1]
\title{There is no $2 \GeV$ tetraquark in the exotic $S$-wave of $\pi \pi$ scattering}

\author[a]{Gilberto Colangelo}

\affiliation[a]{
Albert Einstein Center for Fundamental Physics \\ Institute for Theoretical
Physics \\ University of Bern\\ Sidlerstrasse 5, 3012 Bern, Switzerland}

\emailAdd{gilberto@itp.unibe.ch}

\abstract{We analyse the claim by Guerrieri, H\"aring and
  Su~\cite{Guerrieri:2024jkn}, based on the $S$-matrix bootstrap approach,
  that there is a resonance around $2 \GeV$ in the exotic $S$-wave of
  $\pi \pi$ scattering. Comparing the bootstrap amplitude with the
  Roy-equation representation, we find that a main driver of this pole is a
  large, unphysical bump in the $P$-wave imaginary part around $1.4\GeV$,
  which the authors associate with the $\rho(1450)$. Such a bump is
  excluded by experiment, and its appearance in the bootstrap framework can
  be traced back to how the optimization procedure compensates for deficits
  both at high energy---from the unphysical asymptotic falloff of the
  parametrization---and below $1\GeV$ in the $S0$ wave. The compensation
  mechanism can be understood through the Olsson sum rule: keeping this in
  balance simultaneously generates the unphysical $\rho(1450)$ bump and
  pulls the exotic $S$-wave towards a zero near $2\GeV$, thereby producing
  the resonance. This demonstrates that there is no physical basis for the
  claimed tetraquark.}  \notoc

\begin{document} 

\maketitle\clearpage

\section{Introduction}
\label{sec:intro}
In a recent paper by Guerrieri, H\"aring and Su~\cite{Guerrieri:2024jkn}
(to which we will refer as GHS in the following) the authors predict the
existence of a resonance in the exotic (\textit{i.e.} $I=2$) $S$-wave
around $2 \GeV$. The analysis is based on the $S$-matrix bootstrap
approach~\cite{Paulos:2017fhb,Guerrieri:2018uew} in which a number of free
parameters have been fit to data below $1.4 \GeV$ ($1.15 \GeV$ in the $P$
wave) and chiral constraints have been imposed. If correct this would be
quite an extraordinary prediction, worthwhile testing experimentally or
with lattice
QCD~\cite{Dudek:2012gj,Bulava:2016mks,Fischer:2020jzp,Rodas:2023gma}. Old
$\pi \pi$ scattering experiments have measured this
wave~\cite{Losty:1973et,Hoogland:1977kt}, but did not reach out to the
$2 \GeV$ region, so that an experimental test of this claim will have to
await new ideas, possibly applied to already existing facilities. For
example, the authors of this claim have suggested looking for this
tetraquark in $B$-meson decays at LHCb.

An alternative approach that could in principle allow a double-check of
this claim is represented by the Roy equations~\cite{Roy:1971tc}, which
incorporate the same principles that are the basis of the bootstrap
approach, namely, analyticity, unitarity and crossing symmetry. An
immediate problem with this test is that the Roy equations have been proven
to be valid---assuming Mandelstam analyticity---only up to
$s_1 = 68 M_\pi^2$ ($\sqrt{s_1} = 1.15 \GeV$), well below the mass of the
hypothetical tetraquark. As we will show at the beginning of
Sect.~\ref{sec:RoyS2}, however, extending the Roy representation of the
$S2$ wave up to $2 \GeV$ is well controlled, and the tiny truncation
uncertainty in the partial-wave expansion, which we estimate at
$\cO(10^{-3})$, makes it a reliable diagnostic tool of the bootstrap
findings.

As the title already anticipated, we will conclude that there is no such
pole and, through a comparison with the Roy-equation analysis of
Ref.~\cite{Caprini:2011ky} (to which we will refer as CCL in the
following), we will identify a key driver of this pole: a large, unphysical
bump in the $P$ wave around $1.4 \GeV$, which GHS associate with the
$\rho(1450)$. While the physical $\rho(1450)$ is well
established~\cite{ParticleDataGroup:2026mpi}, it couples mainly to $4\pi$
and sits on the third and fourth Riemann
sheets~\cite{Eden:1964zz,Kato:1965iee,Badalyan:1981xj,Morgan:1992ge},
remaining essentially invisible in the $P$-wave phase and imaginary part,
as shown by experiments~\cite{Hyams:1973zf,Bugg:1996ki}. In the GHS
parametrization, which lacks inelastic cuts, any resonant structure
generated around $1.4\GeV$ is forced \textit{by construction} onto the
second sheet and strongly coupled to $\pi\pi$. By crossing, this unphysical
$P$-wave bump generates a strong upward shift in $\Re t^2_0$ between $1.4$
and $2 \GeV$; combined with a direct suppression of $\Im t^2_0$---both
driven by the bootstrap optimization as it compensates for high-energy and
low-energy $S0$ deficits---this forces the $S2$ amplitude through zero near
$2\GeV$. The rest of this letter is organised as follows: in
Sect.~\ref{sec:RoyS2} we compare the Roy and bootstrap representations of
the $S2$ wave between $1$ and $2 \GeV$; in Sect.~\ref{sec:rho1450} we
analyse the role of the $P$ wave between $1$ and $2 \GeV$ in generating the
tetraquark, whereas in Sect.~\ref{sec:OSR} we identify the Olsson sum rule
as an important mechanism for simultaneously generating both the unphysical
$\rho(1450)$ bump and the tetraquark. Sect.~\ref{sec:concl} summarizes our
findings, and in the appendix we offer a simple explanation of how a
$P$-wave resonance can influence the $S2$ wave.

\section{The $S2$ wave between $1$ and $2 \GeV$: Roy equations vs. bootstrap}
\label{sec:RoyS2}
We study here the $S2$ wave in the region above $s_1$, up to about
$s_2=(2 \GeV)^2$, within the framework of the Roy equations, with the input
and the whole setting as specified in CCL~\cite{Caprini:2011ky} (for
alternative but compatible Roy-equation analyses
see~\cite{Garcia-Martin:2011iqs,Pelaez:2019eqa}). Before doing so, let us
explain why extending the Roy representation of this wave from $s_1$ up to
$s_2$ is well controlled. Because of Bose symmetry, the partial-wave
projection only requires $t \in [-(s-4M_\pi^2)/2, 0]$. For $s_1 \le s \le s_2$ this
range leaves the Lehmann ellipse---whose boundary is set by the support of
the double-spectral functions---only at low integration energies,
$\sqrt{s'} < 1.4 \GeV$. There, the Legendre series for $\Im T(s',t)$
diverges over part of the $t$-range, and truncating the integrand at
$\ell \le 4$ (as in CCL) is an asymptotic-type approximation: it retains
the sizable $D$-wave contribution and neglects $\ell \ge 5$ and the
non-polynomial remainder generated by the double-spectral functions. We
have verified explicitly that at $s = s_2$ the contributions from
$\sqrt{s'} < 1.4 \GeV$ with $\ell \ge 3$ drop rapidly---already by a factor
of $30$ at $\ell=3$, and by more than two orders of magnitude for the $G$
and $H$ waves, down to the $3\times 10^{-3}$ level in $\Re t^2_0(s_2)$.
Evaluating the leading contribution to the double-spectral functions, we
also find that its full fixed-$t$ dispersive integral and its $\ell \le 4$
projection differ by about $10^{-3}$. The truncation uncertainty,
$\cO(10^{-3})$, is therefore negligible compared with the shifts of order
$0.5$ that a pole near $2 \GeV$ would require. For
$\sqrt{s'} \ge 1.4 \GeV$, by contrast, the Lehmann ellipse already covers
the whole projection range for $s \le s_2$, and in CCL the convergent
$\ell \le 4$ sum was shown to match on average the Regge representation
between $1.6$ and $2 \GeV$, above which Regge asymptotics are used
directly.

\begin{figure}[t]
\centering
  \includegraphics[width=9.8cm]{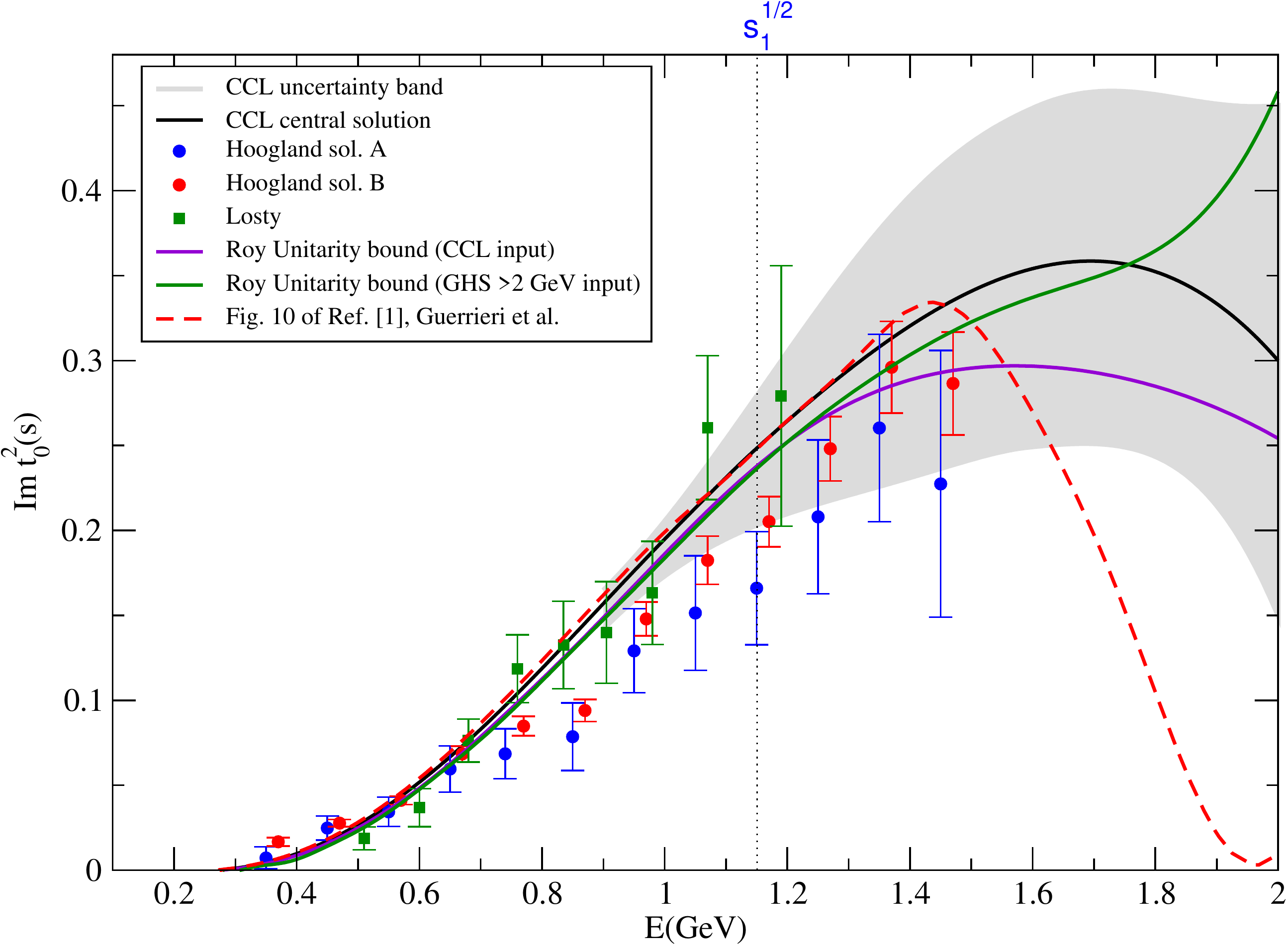}
  \caption{\label{fig:Imt20U} Comparison between $\Im t^2_0(s)$ of CCL and
    GHS, existing data~\cite{Losty:1973et,Hoogland:1977kt} and the
    unitarity bounds obtained with the Roy equations. Note that the GHS
    curve (extracted from~\cite{Guerrieri:2024jkn} by Gemini) satisfies
    unitarity: in the region where it violates the displayed Roy unitarity
    bounds $\Re t^2_0(s)$ from Roy and GHS differ significantly. }
\vspace{-4mm}
\end{figure}

In CCL the Roy equations were solved up to $s_1$, and the first thing we are
going to do here is to calculate the Roy output for the $S2$ wave above
$s_1$, for the central CCL solution. Since $\Im t^2_0(s)$ for
$s_1 \leq s \leq s_2$ is part of the input, the output for $\Re t^2_0(s)$
in the same region allows us to calculate the elasticity
\begin{equation}
  \label{eq:eta20}
  \eta^2_0(s)=\left[\left(1-2 \sigma(s) \Im t^2_0(s)\right)^2+\left(2 \sigma(s) \Re
    t^2_0(s)\right)^2 \right]^{1/2} \, ,
\end{equation}
with $\sigma(s)=\sqrt{1-4M_\pi^2/s}$,
which is not of great interest \textit{per se}. What is more interesting is
to use the output for $\Re  t^2_0(s)$ to obtain a unitarity lower bound for
$\Im t^2_0(s)$: for a given $\Re  t^2_0(s)$, the lowest possible value of
$\Im t^2_0(s)$ is the one that gives $\eta^2_0(s)=1$, so inverting
\eqref{eq:eta20} for $\eta^2_0(s)=1$ provides the desired lower bound:
\begin{equation}
\label{eq:Imt20_lb}
  \Im t^2_0(s) \geq \frac{1}{2 \sigma(s)} \left[1-\sqrt{1- 4 \sigma(s)^2
      \left( \Re t^2_0(s) \right)^2 } \right] \, .
\end{equation}
In the Roy equations the real part on the right-hand side of this bound
also depends on the left-hand side, so the way we use this bound is to
solve the Roy equations for the $S2$ wave all the way up to $s_2$ assuming
elastic unitarity. The outcome is the violet curve in
Fig.~\ref{fig:Imt20U}, which is somewhat lower than the centre of the
uncertainty band of CCL (confirming that by setting $\eta^2_0(s)=1$ one
obtains a lower bound), just because in CCL the inelasticity for this wave
is small but nonzero. In the same plot we also show the curve
for $\Im t^2_0(s)$ extracted from Ref.~\cite{Guerrieri:2024jkn} (see
Fig.~10 therein), which goes to zero close to $s_2$. This curve does not
violate any unitarity bound, of course, since unitarity is imposed within
the bootstrap approach. The fact that it goes below the Roy-equation
unitarity bound only means that the inputs concerning the other waves and
the high-energy behaviour must be different.

To start the search for the origin of the difference in the unitarity bound
in the two approaches we first consider the GHS and the CCL representation
of the $\pi \pi$ scattering amplitude above $s_2$. By looking at the plots
for the cross sections $\sigma_{\pi^+\pi^-}$ and $\sigma_{\pi^-\pi^-}$ in
both papers, it is clear that there are significant differences, but the
curves of GHS fall within the rather broad uncertainty bands of the Regge
representation of Ref.~\cite{Ananthanarayan:2000ht} (also shown in
Ref.~\cite{Caprini:2011ky}). Even though it was concluded in CCL that the
differences between the improved Regge representations and the older one
of~\cite{Ananthanarayan:2000ht} were not significant below $s_1$, the
impact of the difference between CCL and GHS on the $S2$ wave between $s_1$
and $s_2$ can only be assessed by an explicit calculation. We have
therefore reevaluated the unitarity bound with the Roy equations after
replacing the whole CCL input above $s_2$ with the one of GHS.  The
corresponding curve is shown in Fig.~\ref{fig:Imt20U} and is even higher
than the plain CCL unitarity bound: because of the two subtractions (at
fixed $a^0_0$ and $a^2_0$), the high-energy region above $s_2$ has no
direct impact towards generating the pole (as we will see in
Sect.~\ref{sec:OSR}, however, it does play an \emph{indirect}
role). Clearly, the direct origin of the difference must be looked for
below $s_2$, which we are going to do systematically in the next section.

\section{The $P$ wave between $1$ and $2 \GeV$ }
\label{sec:rho1450}

We have systematically evaluated the impact of the remaining differences
between $s_1$ and $s_2$ on the unitarity bound and concluded that---among
the inputs other than the $S2$ wave itself---there is
one single culprit: the $\rho(1450)$ resonance in GHS and in particular the
large bump it produces in the imaginary part of the $P$ wave (see
Fig.~\ref{fig:v1scan} below). This bump is excluded by the data of the
CERN-Munich collaboration~\cite{Hyams:1973zf} as well as by later analyses
of the same data, see, \textit{e.g.}  Ref.~\cite{Bugg:1996ki}.  This
resonance is actually present in the CCL input, but it is barely seen in
$\Im t^1_1$: the reason is that this resonance is only weakly coupled to
$\pi\pi$, and more strongly coupled to $4 \pi$ and appears in the third and
fourth Riemann sheet, reached by going through the inelastic $4 \pi$
cut~\cite{Eden:1964zz,Kato:1965iee,Badalyan:1981xj,Morgan:1992ge}. It does
not appear as a zero (pole) in the first (second) Riemann sheet and does
not generate a rise of the $\delta^1_1$ phase above $\pi$, in contrast to
what GHS find (see Fig.~15 in~\cite{Guerrieri:2024jkn}, where all runs but
one show this rise---the exception will be discussed below). The comparison
between the imaginary parts of the $P$ wave between GHS and CCL is shown in
Fig.~\ref{fig:v1scan}, left panel.
\begin{figure}[t]
  \includegraphics[width=7.5cm]{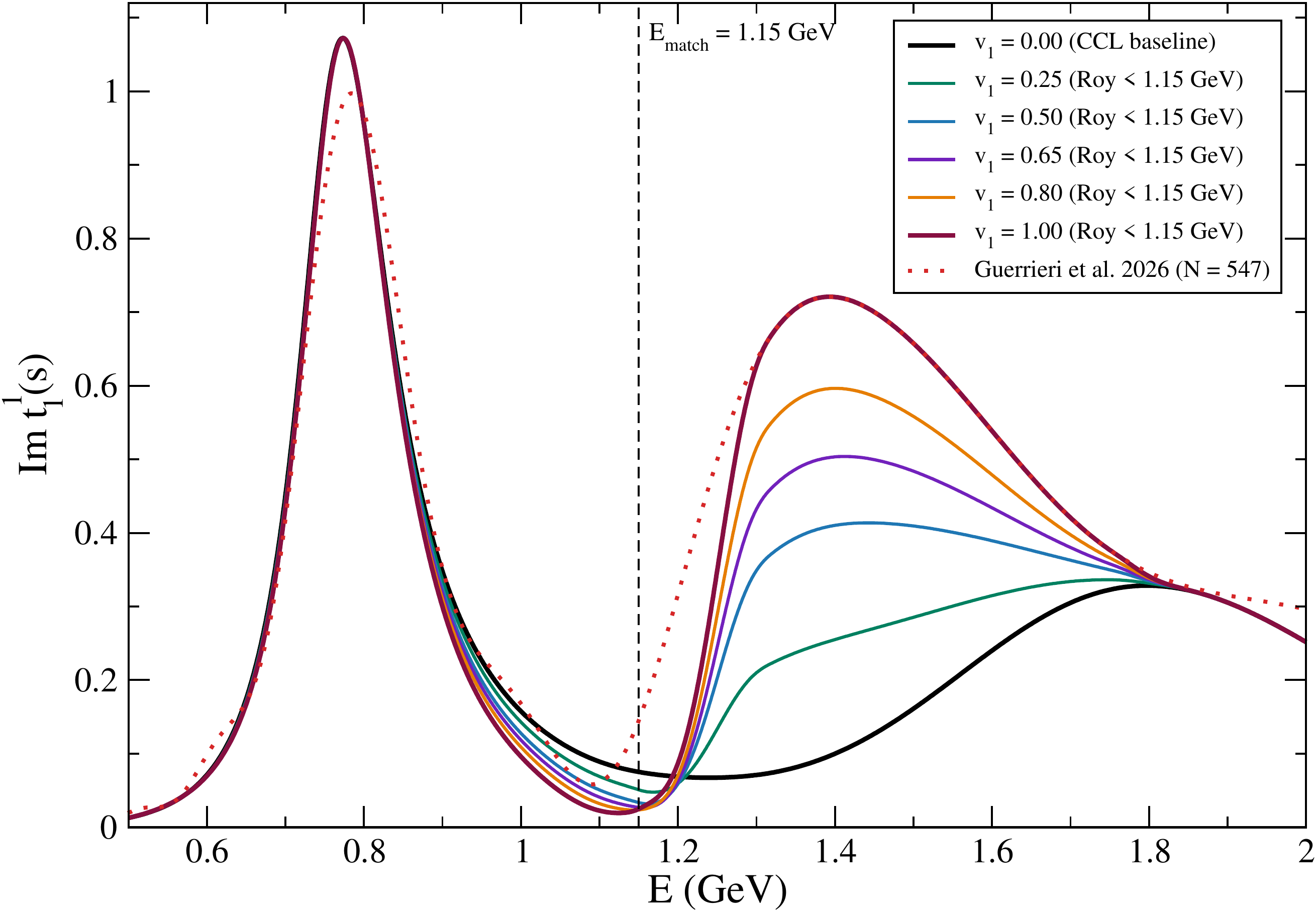}
  \includegraphics[width=7.5cm]{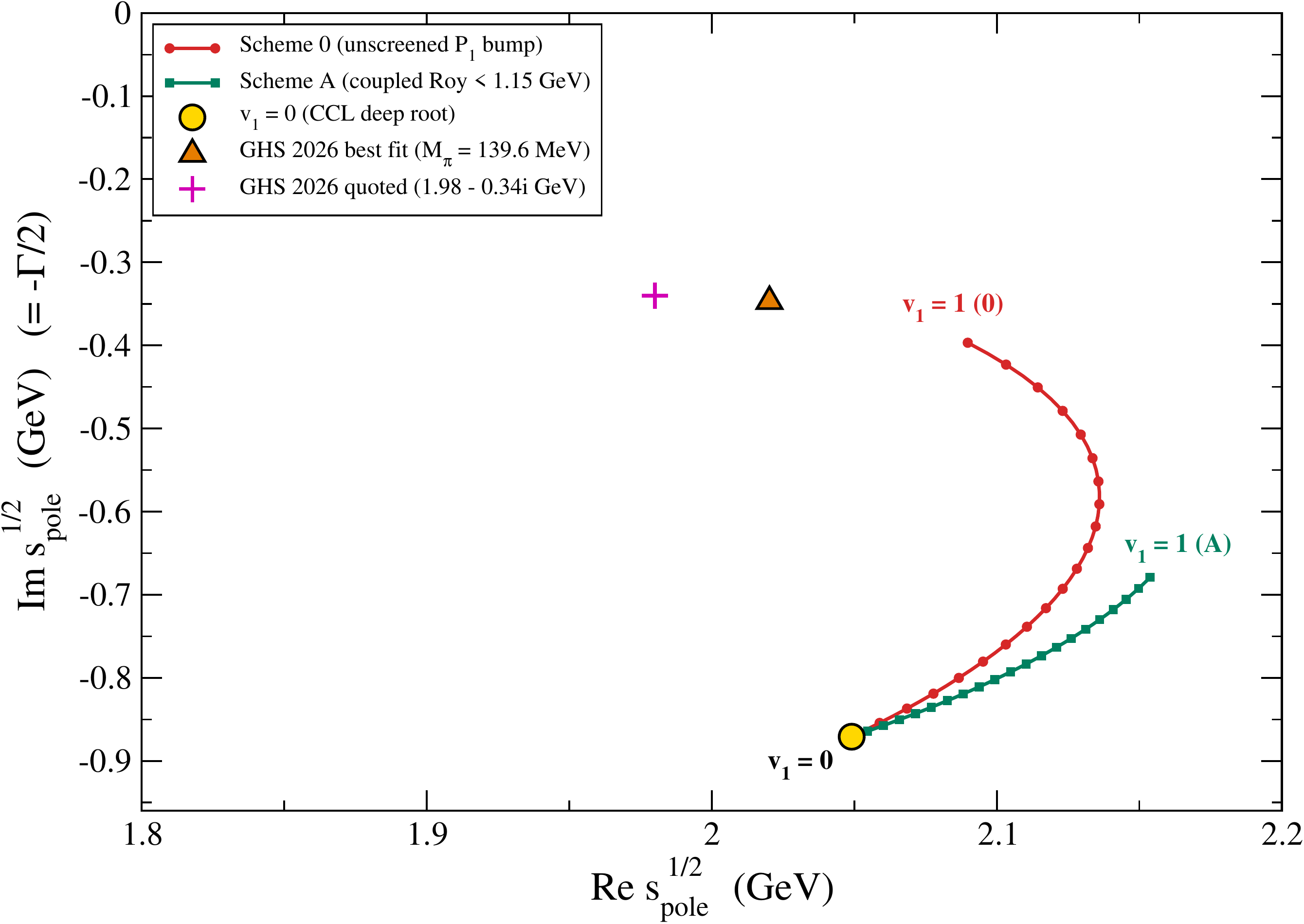}  
  \caption{\label{fig:v1scan} Left: Comparison of the imaginary part of the
    $P$ wave between CCL and GHS, with one-parameter interpolation between
    the two. Right: Trajectories of the pole positions in the $S2$ wave
    corresponding to the $P$ waves on the left obtained in the two different
    schemes as described in the text.}
  \vspace{-4mm}
\end{figure}

To show that this unphysical treatment of this resonance is responsible for
the pole in the $S2$ wave close to $2 \GeV$ we have done the following
exercise. We have defined an interpolation, with parameter $v_1$, between
the imaginary part of CCL and that of GHS, such that when the parameter
$v_1=0$ we get the CCL imaginary part, whereas increasing it to $v_1=1$ we
obtain a curve which coincides with GHS in the bump region. How $\Im t^1_1$
changes with $v_1$ is also shown in Fig.~\ref{fig:v1scan}, left panel. We
have then looked for zeros on the first Riemann sheet in the $S$-matrix of
the $S2$ wave (\textit{i.e.} poles on the second sheet at
$\Im\sqrt{s}<0$). For $v_1=0$ we find a zero for
$\sqrt{s}\simeq 2.05 - i 0.87 \GeV$, too deep into the complex plane to be
of any significance. As we vary $v_1$ from $0$ to $1$, the zero moves
towards the real axis, approaching the position of the zero observed by
GHS, as shown by the red curve on the right panel of
Fig.~\ref{fig:v1scan}.\footnote{Along the whole pole trajectory, from
  $v_1=0$ to $1$, the angular integrals of the partial-wave projection move
  outside the Lehmann ellipse for all $\sqrt{s'} \le 2\GeV$, not only at
  low $\sqrt{s'}$ as on the real axis (Sect.~\ref{sec:RoyS2}). The pole
  positions are therefore properties of the truncated Roy representation
  and need not coincide with those of the true $\pi\pi$ scattering
  amplitude. We use them here only as a diagnostic of the pole-generation
  mechanism in GHS.}

It is worthwhile trying to investigate further the role of this unphysical
bump in the appearance of the tetraquark. First we do this within the
framework of the Roy equations. The exercise described above and which has
produced the red curve on the right panel of Fig.~\ref{fig:v1scan} has been
made by modifying by hand the imaginary part of the $P$ wave above
$1.15 \GeV$ and recalculating the Roy integrals of the $S2$ wave without
first obtaining a solution of the Roy equations corresponding to the new
input. We refer to this as ``Scheme 0'', which shows the effect of a raw,
unscreened bump in the $P$ wave around $1.4 \GeV$. As a next step, which we
refer to as ``Scheme A'', we have first solved the Roy equations below
$s_1$ with this new input for $\Im t^1_1$, and then recalculated the $S2$
wave via the Roy representation. After doing so, we obtain the green curve,
also on the right panel of Fig.~\ref{fig:v1scan}. The pole still moves
towards the real axis but ends up quite far away from it, at
$\sqrt{s}=2.15-i 0.68 \GeV$.\footnote{Solving the coupled $(S0, P1, S2)$
  Roy equations below $1.15 \GeV$ as the $1.4 \GeV$ bump is switched on
  ($v_1 \to 1$) leaves all three waves almost unchanged below $0.85 \GeV$
  (thanks to the two subtractions), while in the $0.95$--$1.15 \GeV$ window
  the principal-value tail of the bump pushes $\delta^1_1$ upward by
  $4^\circ$--$16^\circ$ towards $\pi$, strongly suppressing $\Im t^1_1$
  there (left panel of Fig.~\ref{fig:v1scan}), a distortion which is ruled
  out by precision $P$-wave and form-factor data (see, \textit{e.g.}, the
  most recent measurements~\cite{BaBar:2026pic,CMD-3:2023alj}, or the
  earlier literature cited in~\cite{Colangelo:2018mtw}) and which is partly
  responsible for the screening effect.}

These exercises have shown that adding by hand an unphysical pole in the
$P$ wave around $1.4 \GeV$ generates an increase of $\Re t^2_0(s)$ from a
negative value ($\sim -0.5$ around $1.4 \GeV$) towards zero around
$2 \GeV$. Were it to reach zero, by elastic unitarity
the imaginary part would have to vanish too. This mechanism seems to
explain the appearance of the tetraquark, but it can do so only in part,
because if we first solve the Roy equations and then calculate the zero
corresponding to the tetraquark, we do not get close enough to the GHS
tetraquark. Since the bootstrap parametrization respects analyticity,
crossing, and unitarity by construction---unlike Scheme~0, which violates
the Roy equations below $s_1$---a screening effect analogous to that in
Scheme~A must be present in GHS as well. We therefore need to find another
mechanism to bridge the distance between the pole found in
Scheme~A and the GHS pole. In fact, not only do we need to explain what
compensates the screening effect on the $\rho(1450)$ by the Roy equations,
we also need to explain why the bootstrap approach generates at all the
bump in $\Im t^1_1$ around $1.4 \GeV$. This is not data-driven, since GHS
only fit $P$-wave data up to $1.15\GeV$, so it must be generated by the
inner workings of the bootstrap approach. We will find the answers to both
questions in the following section.

\section{The bootstrap approach and the role of the Olsson sum rule}
\label{sec:OSR}
The bootstrap parametrization is based on the conformal variable 
\begin{equation}
\rho(\sigma,s) = \frac{\sqrt{\sigma-4M_\pi^2}-\sqrt{4 M_\pi^2-s}
}{\sqrt{\sigma-4M_\pi^2}+\sqrt{4 M_\pi^2-s}}\,,
\end{equation}
which maps $s \in [4 M_\pi^2,\infty)$ onto the upper unit semicircle
$\rho(\sigma,s)=e^{i\phi(\sigma,s)}$, $\phi(\sigma,s) \in [0, \pi]$. The
$\pi \pi$ scattering amplitude is represented as a finite polynomial in
$\rho(\sigma,s)$, $\rho(\sigma,t)$, and $\rho(\sigma,u)$ with a few up to
several centres $\sigma \le \sigma_\mathrm{max}$ (see
Ref.~\cite{Guerrieri:2024jkn} for details). Since the polynomial contains
products of these conformal variables and respects crossing symmetry by
construction, it possesses nonzero double-spectral functions (unlike
single-variable representations such as Eq.~\eqref{eq:ASP}, or a
representation of the full amplitude as a sum of partial waves). While this
is a positive aspect of the bootstrap approach, the support of the
double-spectral functions is not correct: in $(s,t)$ it starts at
$s=t=4 M_\pi^2$ instead of the curved Mandelstam boundary
$(s-4 M_\pi^2)(t-16 M_\pi^2)=64 M_\pi^4$ (and $s \leftrightarrow t$, and
similarly for the other channels). This leads in principle to an unphysical
threshold behaviour of the imaginary parts of partial waves with
$\ell \ge 1$, which---if left unconstrained---scale as
$(s-4M_\pi^2)^{\ell+1/2}$ instead of $(s-4M_\pi^2)^{2\ell+1/2}$. In
practice, however, for all waves up to $\ell = L_\mathrm{max}=12$, imposing
$|S^I_\ell(s)|\le 1$ together with the extremization procedure (which
drives $|S^I_\ell(s)| \to 1$ at low energies) suppresses the coefficients
of these unphysical terms to very small values, whereas for
$\ell > L_\mathrm{max}$ only positivity is imposed, though such high spins
are negligible at low energy. Indeed, we have checked that this
imperfection of the double-spectral support has a negligible numerical
effect and no impact on the tetraquark.

Another important consequence of this parametrization concerns the
high-energy behaviour of the amplitudes with a fixed isospin in the
$t$-channel, which reads\footnote{We follow the notation of CCL here:
  $T^I(s,t)$ is the amplitude with isospin $I$ in the $s$-channel and
  $T^{(I)}(s,t)$ the amplitude with isospin $I$ in the $t$-channel.}
\begin{equation}
  \label{eq:GHSas}
\Im T^{(I)}_\mathrm{GHS}(s,0)\stackrel{s\to \infty}{\longrightarrow} \cO(s^{-1/2}) \, , \;
\; I=0,1,2 \, ,
\end{equation}
whereas Regge theory predicts in the $s \to \infty$ limit~\cite{Caprini:2011ky}:
\begin{equation}
  \label{eq:Reggeas}
\Im T^{(0)}(s,0)= \cO(s) \, , \;\;
\Im T^{(1)}(s,0)= \cO(s^{1/2}) \, , \;\;
\Im T^{(2)}(s,0)= \cO(s^0/\ln s) \, , 
\end{equation}
in stark contrast to GHS. This comparison might make the conclusion reached
above, that replacing the high-energy behaviour of CCL with that of GHS has
only a minor impact on the Roy integrals, look surprising. The explanation
is that the Roy equations are doubly subtracted and are therefore not
very sensitive to the high-energy behaviour.
The necessity of two subtractions is due to the $I_t=0$ amplitude, which is
driven by the Pomeron.\footnote{Note that in the $s\leftrightarrow u$ symmetric
channels $I_t=0,2$ after making the first subtraction the second comes for
free, since crossing symmetry implies that the second subtraction constant
vanishes. In GHS $\Re T^{(0,2)}_\mathrm{GHS}(s,0)$ approaches a nonzero
constant at infinity, precluding an unsubtracted relation even for
$I_t=2$.} In the 
$s\leftrightarrow u$ antisymmetric channel $I_t=1$, however, undoing one
subtraction (which requires $T^{(1)}(s,0)/s \to 0$ as $s\to\infty$) yields
the Olsson sum rule (OSR)~\cite{Olsson:1967vr}:
\begin{equation}
  \label{eq:OSR}
2 a^0_0-5 a^2_0 = \frac{3 M_\pi^2}{4 \pi^2} \int_{4 M_\pi^2}^\infty ds \,
\frac{\Im T^{(1)}(s,0)}{s(s-4 M_\pi^2)} \, , 
\end{equation}
where $ T^{(1)}(s,t)=[2T^0(s,t)+3T^1(s,t)-5T^2(s,t)]/6$, which is
explicitly satisfied by the CCL solutions (together with several other sum
rules, see Ref.~\cite{Caprini:2011ky} for details). In GHS this sum rule is
never explicitly enforced (or even mentioned), but since their polynomial
ansatz is bounded at infinity---so that
$T^{(1)}_\mathrm{GHS}(s,0)/s \to 0$ trivially---and respects analyticity, the OSR is
satisfied automatically. We have numerically verified that this is the
case. This allows us to interpret the behaviour of the bootstrap solution
in light of the OSR and to show that it is only through this channel that
the high-energy deficit of the parametrization is able to affect the
system in the low-energy region.

\begin{figure}
\centering
\includegraphics[width=9.8cm]{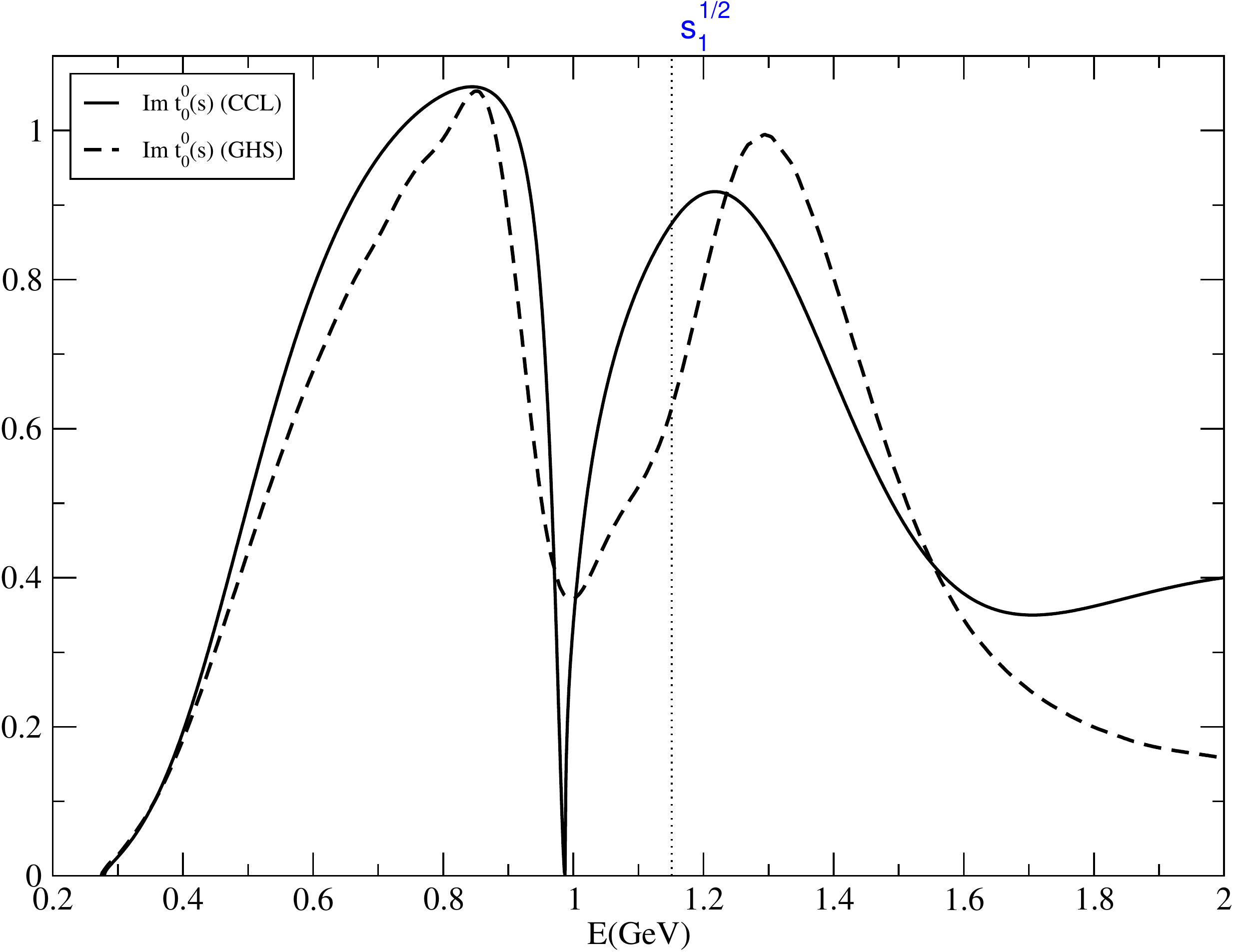}
\caption{\label{fig:Imt00} Comparison of the GHS and CCL imaginary parts of the
  $S0$ wave between threshold and $2 \GeV$.  The GHS
  curve has been extracted from Ref.~\cite{Guerrieri:2024jkn} by Gemini.}  
\vspace{-4mm}
\end{figure}

The GHS optimization procedure consists in maximizing the target functional
$a^1_1 \cos \theta + a^2_0 \sin \theta$ for an appropriately chosen value
of $\pi < \theta < 3 \pi/2$.  This drives $a^2_0$ as negative as possible
at fixed $a^0_0$, thereby maximizing $2a^0_0-5a^2_0$. What exactly happens
is best seen through the lens of the OSR~\eqref{eq:OSR}. The first thing we
observe is that, according to Eqs.~\eqref{eq:GHSas} and \eqref{eq:Reggeas},
the high-energy contribution in GHS is noticeably smaller than in CCL:
whereas the $\rho$-Regge tail above $2 \GeV$ provides $\simeq 0.095$
(\textit{i.e.} nearly half of $-5a^2_0$), GHS obtain only $\simeq 0.072$,
losing almost the entire asymptotic contribution above $3.5 \GeV$. This
missing part of the total must come from other energy regions, but before
we look for the source of this compensation, let us consider the
contribution from low energy, the region below $\sim 1 \GeV$, which is
fixed by chiral constraints and data. While below $\sim 1 \GeV$ the
differences in the $S2$ and $P$ waves are tiny (see Figs.~\ref{fig:Imt20U}
and \ref{fig:v1scan}), in the $S0$ wave (Fig.~\ref{fig:Imt00}) the GHS
curve lies systematically below CCL, starting from the threshold
region. There the energy dependence is dictated by the slope parameter
$b^0_0$ (together with a slightly lower $a^0_0=0.217$ vs.\ $0.220$), which
indeed is lower in GHS than in CCL (see Ref.~\cite{Guerrieri:2024jkn} which
quotes $b^0_{0,\mathrm{GHS}}=0.265$, against
$b^0_{0,\mathrm{CCL}}=0.276$). The area between the two curves, when
integrated with the $1/[s(s-4 M_\pi^2)]$ weight, gives a deficit in the GHS
OSR of $-0.037$ below $1\GeV$, which combined with the high-energy deficit
above $2\GeV$ ($\simeq -0.023$) gives
\begin{equation}
\left.\mathrm{OSR}_\mathrm{GHS}-\mathrm{OSR}_\mathrm{CCL}\right|_{<1\,\GeV\text{ \& }>2\,\GeV}
\simeq -0.06 \, .
\end{equation}
Note that in the twice-subtracted Roy equation for $S2$, this low-energy
$S0$ deficit---just like the $>2\GeV$ replacement in
Sect.~\ref{sec:RoyS2}---actually shifts $\Re t^2_0$ further negative (away
from zero), so its effect towards generating the pole is entirely indirect,
through the OSR. Aside from $-0.012$ absorbed by a slightly smaller
$2a^0_0-5a^2_0$ (half from $a^0_0$ and half from $a^2_0$), the remaining
$\simeq 0.05$ must be compensated by the intermediate-energy region between
$1$ and $2 \GeV$.  Let us now turn our focus onto this energy region and in
particular the $P$ and $S2$ waves (the $S0$ wave plays a lesser role
because of the relative weight of $2/9$ with respect to $\Im t^1_1$ with
which it enters the OSR---we will return to it at the end of the section).

Since $\Im t^1_1$ enters the OSR with a positive weight and $\Im t^2_0$
with a negative one, we clearly see that to accomplish the desired
compensation it is necessary to simultaneously \emph{increase}
$\Im t^1_1(s)$ and \emph{suppress} $\Im t^2_0(s)$ (with respect to CCL)
wherever they are not subject to other constraints, between $1.15$ ($1.4$)
and $2\GeV$ for the $P$ ($S2$) wave.\footnote{Numerically, the $P$-wave bump
supplies most of this compensation ($\simeq +0.04$), whereas in the $S2$
wave even driving $\Im t^2_0$ all the way to zero near $2\GeV$
yields only $\simeq +0.005$ (the small remainder coming from $D$ waves),
yet the extremization still pushes it to that unitarity floor.}
Let us now analyse what happens in
each of these two waves separately. Since GHS set $\eta^2_0(s)=1$ above
$1.4 \GeV$ and their extremal solution tends to saturate
$|S^2_0(s)|\simeq 1$, suppressing $\Im t^2_0$ forces $\delta^2_0(s)$ to
vanish at finite energy. Once an analytic phase on $|S^2_0|\simeq 1$ is
driven from negative values to zero, it crosses zero with positive
slope---generating a nearby second-sheet pole---and rises to the positive
values in Fig.~15 of Ref.~\cite{Guerrieri:2024jkn} (notice that
$\delta^2_0$ appears to flatten out around values between $0.6$--$1.1$, but
it will eventually reach its $s\to\infty$ limit of $\pi$ or $0$). Because
this parametrization can only resolve rapid variations up to scales $s$ of
order a few $\sigma_\mathrm{max}$, the larger $\sigma_\mathrm{max}$, the
longer the ansatz can keep $\delta^2_0<0$ and the higher this zero crossing
moves.

In the $P$ wave, the region free of data constraints starts lower, at
$1.15 \GeV$. Since the $1/[s(s-4M_\pi^2)]$ weight in the OSR favours
placing spectral strength as low as possible, $\Im t^1_1$ gets pushed up
towards the unitarity bound by $1.4 \GeV$. Because $|S^1_1|\simeq 1$ here
too, driving $\delta^1_1$ rapidly through $3 \pi /2$ requires a nearby
first-sheet zero of $S^1_1(s)$, which inevitably drives $\Im t^1_1$ back
down just above the peak---thereby producing the observed localized
bump. We emphasize that the generation of what we have so far called the
``unphysical $\rho(1450)$ bump'' is completely driven by the details of the
implementation of the bootstrap optimization procedure and ends up by sheer
chance having nearly the same mass as the physical $\rho(1450)$.

We have therefore established that there are two important co-drivers of
the tetraquark appearance, both generated by the extremization acting
through the OSR: the $P$-wave bump supplies most of the compensation of the
OSR deficits, while the suppression of $\Im t^2_0$, although numerically
marginal for the OSR, is decisive for the pole. This explains both why the
Roy-equation $S2$ wave has no $2 \GeV$ pole even with the GHS bump in
$\Im t^1_1$ (Scheme A, where the $\Im t^2_0$-suppression co-driver is
missing), and how the two artifacts trade off across Fig.~15 and Table~4 of
Ref.~\cite{Guerrieri:2024jkn}. In their \texttt{N10\_3fo} run,
$\sigma_\mathrm{max}=50\,M_\pi^2$
($\sqrt{\sigma_\mathrm{max}}\simeq 0.97 \GeV$) is too low to resolve a
second rapid $+\pi$ phase rise in $\delta^1_1$ around $1.3$--$1.4 \GeV$, so
the bump in $\Im t^1_1$ is absent; at the same time, no bump is needed to
produce a pole because the same low cutoff $\sigma_\mathrm{max}$ forces
$\delta^2_0$ to turn upward prematurely at $s \simeq 60\,M_\pi^2$
($\simeq 1.1 \GeV$), missing the highest-energy $S2$ data and crossing zero
near $1.7 \GeV$. Once foliations at $\sigma \ge 86\,M_\pi^2$
($\sqrt{\sigma}\ge 1.27 \GeV$) are added, the ansatz has enough resolution
to describe the negative $S2$ data up to $1.4 \GeV$, which pushes the pure
$S2$ zero crossing out to $2.3$--$2.7 \GeV$; however, adding the
$\sigma=86\,M_\pi^2$ scale simultaneously allows the optimizer to switch on
the unphysical $\rho(1450)$ bump, whose positive contribution to
$\Re t^2_0$ pulls that retreating zero back down to $2 \GeV$.

Finally, we comment on why the $S0$ wave does not help compensate the
Olsson-sum-rule deficit, even though $\Im t^0_0$ enters Eq.~\eqref{eq:OSR}
with a positive sign. We believe that this is due to the interplay between
two different regions. Between $1.0$ and $1.27 \GeV$---where the $S0$ data
used by GHS end and $\pi < \delta^0_0 < 3\pi/2$---following the
experimental phase more closely would actually \emph{increase} $\Im t^0_0$
and help the sum rule. Above $1.27 \GeV$ (where
$\delta^0_0 \gtrsim 3\pi/2$), on the other hand, slowing the rise of
$\delta^0_0$ on $|S^0_0|\simeq 1$ does slightly enhance $\Im t^0_0$
relative to CCL (see Fig.~\ref{fig:Imt00}). The contrasting requirements of
the two contiguous regions lead to the trade-off shown by the bootstrap
fit. Overall, between $1$ and $2 \GeV$ the $S0$ wave of GHS contributes
$\simeq 0.003$ \emph{less} to Eq.~\eqref{eq:OSR} than that of CCL, which is
negligible with respect to the contributions of other energy regions and
waves.

\section{Conclusion}\enlargethispage{\baselineskip}
\label{sec:concl}
We have analysed in detail the claim by GHS~\cite{Guerrieri:2024jkn} that
the principles of crossing, analyticity and unitarity, when incorporated in
the bootstrap parametrization and combined with a fit to data and
low-energy chiral constraints, predict the existence of a resonance around
$2 \GeV$ in the exotic $S$ wave of $\pi \pi$ scattering---a tetraquark. We
have first shown that the Roy equations, when applied in the region between
$1$ and $2 \GeV$, do not feature any resonant structure. By doing a detailed
comparison between the inputs to the Roy equations and the bootstrap
implementation of GHS, we have identified the presence of an unphysical
bump in the imaginary part of the $P$ wave around $1.4 \GeV$ as one of the
main driving forces generating the tetraquark.

We have then addressed two seemingly unrelated questions: what else
contributes to the generation of the tetraquark, and why is the bump in the
$P$-wave imaginary part created at all? It turns out that the two questions
have the same answer: a subtle mechanism linking different energy regions
through the once-subtracted dispersion relation that determines $a^2_0$ at
fixed $a^0_0$, namely the Olsson sum rule.  In the GHS approach, two
deficits reduce the non-intermediate contributions to this sum rule: a
structural suppression at high energy, caused by the asymptotic falloff of
the bootstrap parametrization, and a comparable dynamical underestimate of
the $S0$ wave below $1\GeV$. To reproduce a physical value for the Olsson
sum rule, and thereby for $a^2_0$, these missing contributions must be
compensated from intermediate energies: above the fitted data ($1.15 \GeV$
in the $P$ wave, $1.4 \GeV$ in the $S2$ wave), yet below roughly $2 \GeV$
where the $1/[s(s-4M_\pi^2)]$ kernel becomes small.  Since the $P$ and $S2$
waves enter the Olsson sum rule with opposite signs, the extremization, in
compensating the deficit, simultaneously drives:
\begin{enumerate}
\item a suppression of $\Im t^2_0$, which for $|S^2_0|\simeq 1$ forces a
  zero in the $S2$ phase close to $2 \GeV$;
\item a sharp rise in the imaginary part of the $P$ wave at an energy scale
  as low as possible above the fitted data region.
\end{enumerate}
Both effects combined generate the tetraquark, and---while neither of them
is physically justified---in the bootstrap fit they act as an
intermediate-energy surrogate for the missing contributions in Olsson's sum
rule, allowing the ansatz to still reproduce a realistic value of $a^2_0$.
This analysis demonstrates that there is no physical basis to the claim that
in the exotic $S$ wave of $\pi \pi$ scattering there is a tetraquark with a
mass of about $2 \GeV$. 

\vskip 0.5cm
\paragraph{Acknowledgements:}
This project has benefitted from the support of Gemini, also in the form of
a ``Google Antigravity Science Support''. Most of the numerical work
discussed here has been performed by the Gemini 4 Carbon model. The physics
conclusions in this paper have been reached in a dialogue with this
model, much like in a collaboration with another author. Claude has been
used for a final proofreading.

\appendix

\section{How a $P$-wave resonance affects the $S2$ wave}
The fact that a $P$-wave resonance can significantly affect the $S2$ wave is a
consequence of crossing symmetry. In this appendix we illustrate this
phenomenon in a transparent way, without going through Roy integrals or the
bootstrap parametrization. Since the phenomenon only concerns $S$ and $P$
waves, we can rely on the following parametrization of the part of the
isospin-invariant $\pi \pi$ amplitude generated by $S$- and $P$-wave imaginary
parts~\cite{Stern:1993rg,Ananthanarayan:2000ht,Colangelo:2001df}:
\begin{align}
  \frac{A(s,t,u)_\mathrm{SP}}{32 \pi} &= \frac{1}{3} \left(W^0(s) -
                                        W^2(s)\right) + \left[ \frac{3}{2}(s-u)
                        W^1(t) + \frac{1}{2} W^2(t)+(t \leftrightarrow u) \right] .
\label{eq:ASP}
\end{align}
A $P$-wave resonance must appear in the function $W^1(s)$ and we explicitly
write it as $W^1_R(s)= g_R^2/(M_R^2-s- i \epsilon)$ (working in the
narrow-width approximation for simplicity).
When projected on the $I=1$ and $I=2$ channels, this contribution gives:
\begin{align}
T_R^1(s,t,u)&=A_R(t,u,s)-A_R(u,s,t)=48 \pi g_R^2
            \left[\frac{2(t-u)}{M_R^2-s-i\epsilon}+\frac{t-s}{M_R^2-u}-\frac{u-s}{M_R^2-t}
            \right] \, , \nonumber \\
T_R^2(s,t,u)&=A_R(t,u,s)+A_R(u,s,t)=48 \pi g_R^2
            \left[\frac{t-s}{M_R^2-u}+\frac{u-s}{M_R^2-t} \right] \, ,
\end{align}
showing that the resonance appears on the right-hand cut only in the $P$
wave---where its $s$-channel pole projects onto
$\delta t^{1,\mathrm{pole}}_1(s) = g_R^2(s-4M_\pi^2)/(M_R^2-s-i\eps)$,
\textit{i.e.} $\Delta\Im t^1_1(s)=\pi g_R^2(M_R^2-4M_\pi^2)\delta(s-M_R^2)$---while
generating a purely real left-hand-cut contribution in the $S2$ (and $S0$)
wave. To add this resonance without changing the two $S$-wave scattering
lengths ($\Delta a^0_0=\Delta a^2_0=0$), one must include a compensating
subtraction polynomial
\begin{equation}
\delta A^{R1}_\mathrm{SP}(s,t,u)= 32 \pi g_R^2 \left[c_0+c_1 (s-4M_\pi^2) \right], \quad
c_0=-\frac{12 M_\pi^2}{M_R^2}, \;\; c_1=-\frac{9}{2 M_R^2} \, .
\end{equation}
Projecting $T^2_R+\delta T^2$ onto the $S2$ wave yields
\begin{equation}
\Delta \Re t^2_0(s) = 3 g_R^2\!\left[1 - \frac{M_R^2+2s-4M_\pi^2}{s-4M_\pi^2}
  \ln\!\left(1+\frac{s-4M_\pi^2}{M_R^2}\right)\right]
  + \frac{3 g_R^2}{2 M_R^2}(3s-4M_\pi^2) \, .
\end{equation}
The first term ($t$- and $u$-channel exchange) is negative and repulsive,
but bends over and grows only logarithmically for $s \gtrsim M_R^2$,
whereas the subtraction term is positive and grows linearly with $s$,
winning out above threshold. Matching $\pi g_R^2(M_R^2-4M_\pi^2)$ to the
integrated excess weight of the GHS $P$-wave bump over CCL
($\simeq 0.62\GeV^2$, which for $M_R=1.40\GeV$ gives $g_R^2\simeq 0.104$),
one finds at $\sqrt{s}=2.0\GeV$ that the raw exchange gives $-0.55$ while
the subtraction polynomial gives $+0.95$, leaving a net positive shift
$\Delta \Re t^2_0(2.0\GeV)\simeq +0.40$---in quantitative agreement with
our unscreened Scheme~0 Roy calculation ($+0.36$ at $1.98\GeV$) without
performing any dispersion integral.

\clearpage
\let\jhepthebib\thebibliography
\renewcommand{\thebibliography}[1]{\jhepthebib{#1}\setlength{\itemsep}{3.5pt}}
\bibliographystyle{apsrev4-1_mod_2}
\bibliography{roychiral}

\end{document}